\documentclass[aps, amsmath, amssymb, reprint,superscriptaddress, showkeys]{revtex4-2}

\usepackage[T1]{fontenc}
\usepackage{babel}
\usepackage[dvipsnames]{xcolor}
\usepackage{mathtools,amsmath, amssymb, physunits, bm, braket, pgf}
\usepackage{graphicx, float}

\definecolor{lila}{RGB}{103,70,235}
\usepackage{hyperref}

\hypersetup{
  colorlinks,
  citecolor=lila,
  linkcolor=lila,
  urlcolor=lila}

\newcommand{\Imop}{\operatorname{Im}}
\newcommand{\Reop}{\operatorname{Re}}
\newcommand{\ii}{\mathrm{i}}
\newcommand{\dd}{\mathrm{d}}

\newcommand{\E}{\bm{E}}
\newcommand{\B}{\bm{B}}
\newcommand{\A}{\bm{A}}
\newcommand{\C}{\bm{C}}
\newcommand{\svec}{\bm{s}}

\newcommand{\khat}{\hat{\bm{k}}}
\newcommand{\zhat}{\hat{\bm{z}}}

\newcommand{\eR}{\hat{\bm{e}}_{R}}
\newcommand{\eL}{\hat{\bm{e}}_{L}}
\newcommand{\ex}{\hat{\bm{e}}_{x}}
\newcommand{\ey}{\hat{\bm{e}}_{y}}

\newcommand{\DI}{\Delta I}
\newcommand{\QH}{Q_H}
\newcommand{\Hem}{\mathcal H_{\rm em}}

\begin{document}

\title{Quantum inverse Faraday effect from optical hopfions}

\author{Emma Minarelli}
\email{emma.minarelli@umk.pl}
\affiliation{Institute of Physics, Faculty of Physics, Astronomy and Informatics, Nicolaus Copernicus University, Grudzi{\k a}dzka 5/7, 87–100 Toru{\' n}, Poland}
\affiliation{Institute of Advanced Studies, Nicolaus Copernicus University, Wile{\' n}ska 4, 87-100 Toru{\' n}, Poland}
\affiliation{Department of Physics and Astronomy, Chalmers University of Technology, 412 96 G{\"o}teborg, Sweden}
\author{R. Matthias Geilhufe}
\email{matthias.geilhufe@chalmers.se}
\affiliation{Department of Physics and Astronomy, Chalmers University of Technology, 412 96 G{\"o}teborg, Sweden}

\date{\today}

\begin{abstract}
We study the interaction of topological light with matter. Illuminating a non-absorbing material with light with a non-zero optical helicity yields a magnetization, an effect known as the inverse Faraday effect. Optical hopfions are a class of light with a topologically quantized helicity. We show that a non-absorbing material illuminated by optical hopfions gives rise to a quantum inverse Faraday effect. In the quantum inverse Faraday effect, the induced magnetisation is proportional to the topological invariant Hopf index of the incoming optical hopfion, which is of integer value. Hence, this mechanism allows to develop sensors which are capable to determine the topological index of the incoming light by measuring the quantised magnetic response, with potential applications in optical communication technology. 
\end{abstract}

\maketitle

Quantized response is typically driven by a trivial perturbation acting on a system governed by a topological invariant. Important examples are the integer ~\cite{vonklitzing1980,thouless1982}, fractional~\cite{tsui1982,laughlin1983}, anomalous~\cite{Haldane1988,chang2013} and spin~\cite{kane2005quantum,Bernevig2006} quantum Hall effects or the topologically quantized  magneto-electric effect ~\cite{qi2008,essin2009,zhang2019topological}. This quantized response could also be verified on ultrashort time-scales, where the materials topology was introduced by laser light ~\cite{mciver2020}.

In recent years structured light has gained traction as one of the most promising areas of modern optics and offering also relevant technological applications ~\cite{rosales2024perspective} for optical communication and information storage ~\cite{agrell2024roadmap,peters2026topological}, metrology ~\cite{rendon2021deeply} and imagining ~\cite{kozawa2018superresolution}. It enables several parameters and degrees of freedom to shape ~\cite{wan2023ultra}, as well as complex photonic spin texture ~\cite{forbes2021structured, shen2024optical, he2022towards} and emergent topological structures, such as optical skyrmions in $2D$ ~\cite{shen2022generation} and hopfions in $3D$ ~\cite{sugic2021particle,shen2023topological}. Free-space optical topological textures of structured light extend the standard light-matter paradigm as a novel approach to induce and control material properties. 

Here we discuss topological light matter interaction, reversing the aforementioned logic of quantized response. We propose that topological light illuminating on a trivial material produces a quantized response. As a leading example, we use the inverse Faraday effect (IFE), describing the optically induced \(dc\)-magnetization \(\bm M^{\rm IFE}\) in a transparent material \cite{van1965optically,pershan1966theoretical}.
We show that an optical hopfion generates an inverse Faraday effect with a quantized average magnetization. For the optical hopfion, we adopt Ra\~nada's framework of a knotted electromagnetic field ~\cite{ranada1989topological,ranada1995electromagnetic}. 
This result brings potential for applications in optical information transfer and encryption communication protocols.

\begin{figure}[]
  \centering
\includegraphics[width=\linewidth]{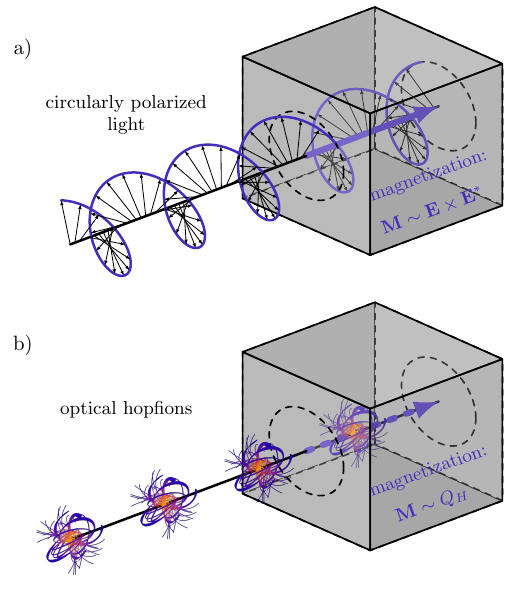} 
    \caption{Inducing magnetization with light. a) Conventional inverse Faraday effect: circularly polarized light induces a static magnetization in a non-absorbing material. b) Quantum inverse Faraday effect: optical hopfions induce a quantized average magnetization in a non-absorbing material. }
    \label{fig:schematic}
\end{figure}

In the weak-field, transparent regime, the inverse Faraday
effect produces a magnetization that is quadratic in the
optical electric-field amplitude. We consider a homogeneous,
isotropic medium with real refractive index $n$ and unit
relative magnetic permeability, and neglect dispersion
corrections. For a transverse plane wave propagating along
$\hat{\mathbf z}$, the longitudinal magnetization density is
\cite{pershan1966theoretical}
\begin{equation}
 M_\parallel^{\rm IFE}
 =\frac{V\lambda_0}{2\pi c}(I_R-I_L)
 =\frac{V}{\omega}\DI,
 \label{eq:pershan}
\end{equation}
where $V$ is the Verdet constant,
$\lambda_0=2\pi c/\omega$ is the vacuum wavelength,
and $\DI=I_R-I_L$ is the difference between the intensities
of the right- and left-circular components inside the medium.
These relations also apply locally to leading order for a
forward paraxial beam.

Using Gaussian CGS units and the field convention
$\E(\mathbf r,t)=\Reop
[\E_\omega(\mathbf r)e^{-i\omega t}]$, the intensity difference is
\begin{equation}
 \DI
 =\frac{nc}{8\pi}\left(|E_R|^2-|E_L|^2\right)
 =\frac{nc}{8\pi}\,\hat{\mathbf z}\cdot
 \Imop(\E_\omega^\star\times\E_\omega).
 \label{eq:deltaI-bilinear}
\end{equation}
The field bilinear
$\Imop(\E_\omega^\star\times\E_\omega)$ is an axial vector
that is odd under time reversal and even under spatial
inversion, matching the transformation properties of
magnetization \cite{bliokh2015transverse}.
Equation~\eqref{eq:deltaI-bilinear} identifies the local
circular-polarization imbalance that controls the
longitudinal inverse Faraday response.

This response can equivalently be expressed through optical
helicity. In the nondispersive medium considered here, the
cycle-averaged helicity density is
\cite{Alpeggiani2018}
\begin{equation}
 h=-\frac{n}{8\pi\omega}
 \Imop(\E_\omega^\star\cdot\B_\omega)
 =\frac{n^2}{8\pi\omega}
 \left(|E_R|^2-|E_L|^2\right),
 \label{eq:helicity-density-circular}
\end{equation}
where the second equality uses
$\B_\omega=n\hat{\mathbf z}\times\E_\omega$.
The helicity density is a pseudoscalar, even under time
reversal and odd under spatial inversion. Combining
Eqs.~\eqref{eq:pershan}--\eqref{eq:helicity-density-circular}
gives
\begin{equation}
 \DI=\frac{c\omega}{n}h,
 \qquad
 M_\parallel^{\rm IFE}=\frac{Vc}{n}h.
 \label{eq:M-h}
\end{equation}
This provides a helicity representation of the ordinary
inverse Faraday effect. The derivation and its relation to
the longitudinal optical spin density are given in the
Supplementary Material.

We now consider a spatially localized optical wave packet
with nontrivial topology and a narrow bandwidth around
$\omega_0$. The sample dimensions are much larger than the
extent of the wave packet in every direction. At the time
of interest, the field is well inside the sample and
negligible at its boundaries, allowing spatial integrals
of the optical response to be extended to all space.
The average magnetization remains defined over the finite
physical sample volume $\Omega$.
All subsequent equalities are understood within the
large-sample, narrowband, forward paraxial, and nondispersive
approximations, with optical-cycle averages evaluated at
a fixed time of the slowly varying envelope.

The total electromagnetic helicity is
\begin{equation}
 \Hem\equiv\int_{\mathbb R^3}h\,\dd^3r
 =-\frac{n}{8\pi\omega_0}
 \int_{\mathbb R^3}
 \Imop(\E_{\omega_0}^\star\cdot\B_{\omega_0})\,\dd^3r.
 \label{eq:Hem}
\end{equation}
Integrating Eq.~\eqref{eq:M-h} over the sample gives
\begin{equation}
 \overline{M}_\parallel^{\rm IFE}
 \equiv\frac{1}{\Omega}
 \int_{\rm sample}M_\parallel^{\rm IFE}(\mathbf r)\,\dd^3r
 =\frac{Vc}{n\Omega}\Hem.
 \label{eq:M-average-helicity}
\end{equation}
Thus, the sample-averaged response measures the total optical
helicity contained in the sample under the stated assumptions.

A connection to an integer topological index requires
additional structure. We assume that the map defining the
field topology approaches a unique, direction-independent
value at spatial infinity, permitting the compactification
$\mathbb R^3\cup\{\infty\}\simeq S^3$.
In Ra\~nada-type electromagnetic constructions, helicity
integrals can be related to Hopf indices $\QH$ for specified
field normalizations
\cite{ranada1989topological,ranada1990knotted,ranada1992topological,ranada1997two,irvine2008linked,arrayas2015electromagnetic,smith2017properties}.
For the present application, consider a field family
satisfying
\begin{equation}
 \Hem=\mathcal H_0\QH,
 \qquad
 \QH\in\mathbb Z,
 \label{eq:hopf-normalization}
\end{equation}
where $\mathcal H_0$ is a classical normalization scale with
units of action. This scale is specified independently of
$\QH$ and held fixed when comparing different topological
sectors. Equation~\eqref{eq:hopf-normalization} must hold for
the physical electromagnetic helicity inside the medium;
the existence of a Hopf index for a polarization texture
alone does not establish this relation.
\begin{figure}
    \centering
    \includegraphics[width=\linewidth]{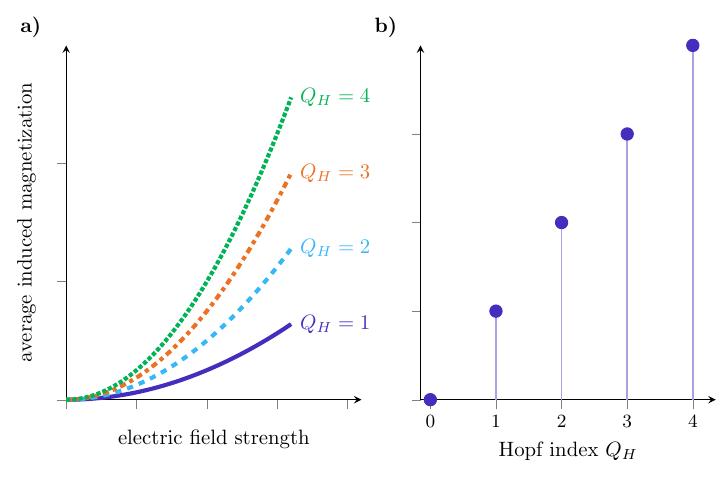} 
    \caption{Quantum IFE. a) Each curve represents a smoothly increasing input field amplitude which corresponds to a rescaled $\overline{M}_\parallel^{\rm IFE}$ value while the field remains in the same topological class. b) The measured quantised magnetisation response uniquely identifies the topological index $\QH$.}
    \label{fig:qualitative_Q}
\end{figure}

For a field family satisfying this condition within the
approximations above, Eq.~\eqref{eq:M-average-helicity}
becomes
\begin{equation}
 \overline{M}_\parallel^{\rm IFE}
 =\frac{Vc}{n}\frac{\mathcal{H}_0}{\Omega}\QH.
 \label{eq:M-top_density}
\end{equation}
The corresponding total magnetic moment is
\begin{equation}
 \mathcal M_\parallel^{\rm IFE}
 =\Omega\overline{M}_\parallel^{\rm IFE}
 =\frac{Vc}{n}\,\mathcal{H}_0\QH.
 \label{eq:M-top}
\end{equation}
At fixed field normalization, material parameters, and sample
volume, the average magnetization is proportional
to the Hopf index. Hence, the magnetization is quantized and changes in integer steps, depending on the realized Hopf index.

Note that the dimensional response remains dependent on the classical field amplitude. A rescaling of the electric and magnetic fields by 
$\E\rightarrow\alpha\E$ and $\B\rightarrow\alpha\B$ preserves the topology but multiplies $\Hem$, $\mathcal H_0$, and the induced magnetization by $\alpha^2$. The discrete dependence on $\QH$ therefore applies to comparisons at fixed normalization, see Fig.~\ref{fig:qualitative_Q} depicting qualitatively the quantum IFE.
For $\QH=0$, Eq.~\eqref{eq:M-top_density} gives zero
sample-averaged magnetization within the specified family;
local contributions can nevertheless remain nonzero and
cancel upon integration.

As numerical demonstration of the quantised effect,
we consider a room-temperature terbium gallium garnet (TGG) crystal of volume
$\Omega=1\,\mathrm{mm}^3$, illuminated by a forward-propagating pulse of
duration $100\,\mathrm{fs}$ at a vacuum wavelength of $1064\,\mathrm{nm}$.
For $n\simeq1.95$, the pulse extends approximately $15\,\mu\mathrm{m}$
along the propagation direction and can be contained well within the
crystal. In the narrowband limit, the electromagnetic helicity can be
calibrated from the in-medium pulse energies in the two circular
components, $\mathcal H_{\rm em}\simeq(U_R-U_L)/\omega_0$.
For a reference state with $Q_H=1$, choosing $U_R-U_L=1\,\mathrm{nJ}$
therefore fixes $\mathcal H_0=5.65\times10^{-25}\,\mathrm{J\,s}$.
Using the measured Verdet magnitude
$|V|=36.4\,\mathrm{rad\,T^{-1}m^{-1}}$ at this
wavelength~\cite{slezak2015wavelength}, Eq.~\eqref{eq:M-top_density}
predicts a magnetization step of
$|\Delta\overline M_\parallel^{\rm IFE}|\simeq
3.2\times10^{-6}\,\mathrm{A\,m^{-1}}$ per unit change in $Q_H$,
corresponding to a total magnetic moment of
$3.2\times10^{-15}\,\mathrm{A\,m^2}$ per step.

An experimental test would compare pulses prepared at the same classical
normalization, with $Q_H$ determined independently from the reconstructed
electromagnetic field inside the crystal. Once $\mathcal H_0$ is fixed by
the reference pulse, the measured helicity and transient magnetic moment
should both scale with $Q_H$ without further amplitude adjustment.
The magnetization could be probed by time-resolved Faraday rotation,
calibrated with circularly polarized reference pulses of the same spectrum
and duration and corrected for the pump--probe overlap. This calibration
is important in TGG because the subpicosecond inverse Faraday response
can differ from the value inferred from the quasistatic Verdet
constant~\cite{mikhaylovskiy2012ultrafast,gorelov2013terahertz}.
The numerical step above is thus a reference prediction for a field
family satisfying Eq.~\eqref{eq:hopf-normalization}.

Experiments have realized knots and links in optical vortex lines,
where the complex field amplitude vanishes~\cite{leach2005vortex,dennis2010isolated},
and knots in lines of circular polarization~\cite{larocque2018reconstructing}.
Three-dimensional measurements of the polarization and phase of laser beams
have revealed first- and second-order skyrmionic hopfions,
with contours of constant polarization linking once and twice,
respectively~\cite{sugic2021particle,ehrmanntraut2023optical}.
Higher-order polarization textures with tunable Hopf index have also been
demonstrated~\cite{shen2023topological}.
Experiments with pulsed fields have produced scalar optical hopfions with
linked constant-phase curves~\cite{wan2022scalar} and toroidal helical
microwave pulses~\cite{shi2026toroidal}.
In Ra{\~n}ada's solution, the instantaneous electric field lines and the
instantaneous magnetic field lines each form a Hopf
fibration~\cite{ranada1990knotted,irvine2008linked}.
To our knowledge, a direct experimental realization of the freely
propagating Ra{\~n}ada hopfion remains outstanding.

\begin{figure}
    \centering
    \includegraphics[width=0.99\linewidth]{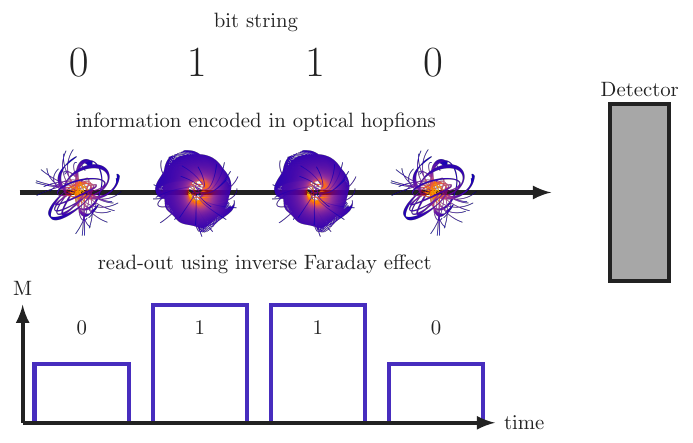} 
    \caption{Thought-experiment of quantum IFE: an incoming topological hopfion field carrying classical bits irradiates on a trivial material. Based on Eq.~\eqref{eq:M-top_density}, a quantised magnetic response is induced only in correspondence of a topologically protected signal and it is macroscopically measurable. }
    \label{fig:communication}
\end{figure}

We suggest an application of the quantum inverse Faraday effect in the context of optical communication. The key advantage of structured light in information encoding stems on its multi degree of freedom which allows for larger stream capacity, topologically secured and robustness against perturbation~\cite{wan2023ultra}. Knotted and linked optical structures have been shown to provide both good stability and high capacity for topological information encoding~\cite{kong2022high}. Here we combine the derived macroscopic signature of topologically quantized magnetic response $\overline{M}_\parallel^{\rm IFE}$ with the single classical bit of information carried by each hopfion from the emitter such that we establish a discrete alphabet for encoding. In the thought-experiment, see Fig.~\ref{fig:communication}, a signal is emitted from a source to illuminate a detector composed of a trivial material. The receiver measures the magnetization response. Only a discrete set of values fulfils Eq.~\ref{eq:M-top}, allowing to store digital units on the possible topological Hopf indexes. 

In summary, we showed that electromagnetic hopfion, i.e., topological light characterized by a Hopf index induces an average magnetization, in the form of the quantum inverse Faraday effect. This result is distinct from the previously described topological inverse Faraday effect, emerging in topological magnetic structures~\cite{taguchi2012ultrafast}. Recently, transferring encoded parameters from the light beam into the material has been discussed in the context of quantum printing~\cite{AeppliBalatsky2025}. It has been shown that structured light can induce and stabilize currents in superconducting circuits~\cite{yerzhakov2024} and imprint vortices in superconductors~\cite{yeh2025a,yeh2025b}. Similarly, optical vortices with orbital angular momentum of light are used to directly imprint skyrmionic textures in magnetic materials such as ferromagnets \cite{fujita2017ultrafast},  multiferroic materials \cite{gao2023dynamical} and ferroelectric thin film \cite{gao2024dynamical}. Spin–orbital coupled vector beams were measured to control magnetic domain wall switching \cite{khalid2024role}. While experimentally challenging, fine-tuned harnessing of the multi degree structured light has relevance both in fundamental science and in optical technology. Our current result opens a new path in controlling the response of trivial materials exposed to topological structured light.

~\\
\noindent \textit{Acknowledgment --}
We acknowledge inspiring discussions with Vivek Unikandanunni, Christina Psaroudaki and Christian Sp\r{a}nsl\"{a}tt Ruggarn. EM is grateful to the support of the National Science Centre, Poland, grant number 2023/50/E/ST3/00451. EM thanks Sonja Franke-Arnold, Stephen McVitie and Niclas Westerberg for stimulating feedback discussed during her visit at University of Glasgow supported from COST Action Polytopo CA23134 by COST (European Cooperation for Science and Technology). Furthermore, we acknowledge support from the Swedish Research Council (VR starting Grant No. 2022-03350), the Olle Engkvist Foundation (Grant No. 229-0443), the Knut and Alice Wallenberg Foundation (Grant No. 2023.0087), and Chalmers University of Technology, via the Areas of Advance Nano and Materials Science.

\bibliography{biblio.bib}
\clearpage

\onecolumngrid 
\begin{center}
  \textbf{\large Supplementary Material:}\\[2mm]
  \textbf{\large Quantum inverse Faraday effect from optical hopfions}\\[4mm]
  Emma Minarelli$^{1,2,3}$ and R. Matthias Geilhufe$^{3}$\\[2mm]
  {\small\itshape $^{1}$Institute of Physics, Faculty of Physics, Astronomy and Informatics, Nicolaus Copernicus University, Grudzi{\k a}dzka 5/7, 87–100 Toru{\' n}, Poland\\
                  $^{2}$Institute of Advanced Studies, Nicolaus Copernicus University, Wile{\' n}ska 4, 87-100 Toru{\' n}, Poland\\
                  $^{3}$Department of Physics and Astronomy, Chalmers University of Technology, 412 96 G{\"o}teborg, Sweden}
\end{center}
\vspace{6mm}

\setcounter{section}{0}
\setcounter{equation}{0}
\setcounter{figure}{0}
\setcounter{table}{0}
\renewcommand{\thesection}{S\arabic{section}}
\renewcommand{\thesubsection}{\thesection.\arabic{subsection}}
\renewcommand{\theequation}{S\arabic{equation}}
\renewcommand{\thefigure}{S\arabic{figure}}
\renewcommand{\thetable}{S\arabic{table}}

%###############
\section{Basics of the model}
We introduce the polarization conventions, the classical electromagnetism formalism for the Gaussian CGS system of units and alternative formulations of the leading term  \( \Imop(\E^\star\times\E) \) producing IFE. We consider a non-magnetic material, i.e., $\vec{D} = n^2 \vec{E}$ and $\vec{H} = \vec{B}$ in Gaussian CGS units.  

%###############
\subsection{Circular Basis and Helicity}
We consider monochromatic fields of the general form
\begin{equation}
  \mathcal{O}(\bm r,t)=\Reop [\bm O_\omega(\bm r)e^{-\ii\omega t}] \, ,
\label{eq:def-field}
\end{equation}
valid for electromagnetic vector potential and fields \(\mathcal{O}=\mathcal{A},\mathcal{C},\mathcal{E},\mathcal{B} \) and their corresponding complex field amplitudes \( \bm O_\omega= \A_\omega,\C_\omega,\E_\omega,\B_\omega\). In Gaussian CGS units, the electric and magnetic fields have
the same dimensions, $[E]=[B]={\rm g^{1/2}\,cm^{-1/2}\,s^{-1}}$.

For a transverse plane wave component in vacuum, we choose $\bm k=k\zhat$, with $k=\omega/c$, and introduce the circular polarization basis (CPB) \cite{sakurai2020modern}. 
We assign helicity convention \(\sigma=+1\) right and \(\sigma=-1\) left polarization. 
This choice fixes the correspondence between polarization states on the Poincar\'e sphere and unit vector orientation of the circular basis. 
The CPB transformation from Cartesian basis reads
\begin{equation}
\begin{pmatrix} \eR \\  \eL \end{pmatrix} 
= \dfrac{1}{\sqrt{2}} \begin{pmatrix}	1 & \ii \\ 1 & -\ii \end{pmatrix} 
\begin{pmatrix}	\ex\\  	\ey \end{pmatrix} \,,
\label{eq:vec_cpb-cart}
\end{equation}
The circular basis vectors $\eR$ and $\eL$ are orthogonal
to $\khat=\zhat$ and satisfy
\begin{equation}
  \begin{aligned}
  & \hat{\bm e}^{\star}_{\sigma} \times \hat{\bm e}_{\sigma^\prime} = \ii  \sigma\khat \,\delta_{\sigma\sigma^\prime} \, \\
  &\hat{\bm e}^{\star}_{\sigma}\cdot\hat{\bm e}_{\sigma^\prime} =\delta_{\sigma\sigma^\prime} \,,
  \end{aligned}
  \label{eq:cpb}
\end{equation}
that means
\begin{equation}
  \begin{aligned} 
  &\eR^\star\times\eR=+\ii\khat \, \leftrightarrow \, \khat\times\eR=-\ii\eR,\qquad
   \eL^\star\times\eL=-\ii\khat \, \leftrightarrow \,  \khat\times\eL=+\ii\eL,
  \qquad \eR^\star\times\eL=\eL^\star\times\eR=0 \,, \\
  & \eR^\star \cdot \eR = \eL^\star \cdot \eL = 1\,, \quad \eR \cdot \eR = \eL \cdot \eL = 0 \,.
   \end{aligned}
\end{equation} 
From Eq.~\eqref{eq:vec_cpb-cart}, the electric field amplitudes therefore transform as
\begin{equation}
	\begin{pmatrix}	E_R \\ E_L 	\end{pmatrix} = \dfrac{1}{\sqrt{2}} 
	\left(\begin{array}{rr}
	     1 & -\ii \\ 1 & \ii \end{array}\right) \begin{pmatrix}	E_x \\ E_y	\end{pmatrix} \,,
    \label{eq:amplitude_cpb-cart}
\end{equation}
such that \(\E_\omega=E_R\eR+E_L\eL\).

%###############
\subsection{Classical electromagnetism via vector potentials}

We consider source-free monochromatic radiation fields in vacuum.
We choose transverse vector potentials satisfying
$\nabla\cdot\mathcal{A}=\nabla\cdot\mathcal{C}=0$,
with vanishing scalar potentials. The complex amplitude of
$\mathcal{A}$ can be expanded in plane wave components as
\begin{equation}
  \A_\omega(\bm r)
  = \sum_{\bm k}\A_\omega(\bm k)e^{\ii\bm k\cdot\bm r}
  = \sum_{\bm k}\sum_{\sigma=\pm1}
    a_{\sigma\bm k}\hat{\bm e}_\sigma(\hat{\bm k})
    e^{\ii\bm k\cdot\bm r},
  \qquad |\bm k|=\frac{\omega}{c}.
  \label{eq:A-angular-spectrum}
\end{equation}
Here, the sum denotes a plane wave expansion and is replaced
by an integral for a continuous angular spectrum.
For each wavevector, the circular basis is defined relative
to $\hat{\bm k}$, and
$\bm k\cdot\A_\omega(\bm k)=0$.
The coefficients $a_{\sigma\bm k}$ are complex classical
mode amplitudes.

The real vector potential follows from
Eq.~\eqref{eq:def-field},
\begin{equation}
  \mathcal{A}(\bm r,t)
  = \frac{1}{2}\left[
      \A_\omega(\bm r)e^{-\ii\omega t}
      + \A_\omega^\star(\bm r)e^{\ii\omega t}
    \right].
\end{equation}

In the dual-symmetric formulation of vacuum electromagnetism
\cite{bliokh2013dual}, the fields are expressed through the
two vector potentials as
\begin{equation}
      \mathcal{E}  = -\frac{1}{c}\frac{\partial\mathcal{A}}{\partial t}
     = -\nabla\times\mathcal{C},\qquad
    \mathcal{B}
    = \nabla\times\mathcal{A}
     = -\frac{1}{c}\frac{\partial\mathcal{C}}{\partial t}.
    \label{eq:dual-potentials}
\end{equation}
In Gaussian CGS units, both vector potentials have dimensions
$[A]=[C]={\rm g^{1/2}\,cm^{1/2}\,s^{-1}}$.
Using the $e^{-\ii\omega t}$ convention, the time-derivative
relations in Eq.~\eqref{eq:dual-potentials} give
\begin{equation}
  \E_\omega(\bm r)
  = \frac{\ii\omega}{c}\A_\omega(\bm r),
  \qquad
  \A_\omega(\bm r)
  = -\ii\frac{c}{\omega}\E_\omega(\bm r),
  \label{eq:A-E-phasor}
\end{equation}
and
\begin{equation}
  \B_\omega(\bm r)
  = \frac{\ii\omega}{c}\C_\omega(\bm r),
  \qquad
  \C_\omega(\bm r)
  = -\ii\frac{c}{\omega}\B_\omega(\bm r).
  \label{eq:C-B}
\end{equation}
These relations hold for the complete monochromatic field.

For each plane wave component, the curl relation becomes
\begin{equation}
  \B_\omega(\bm k)
  = \ii\bm k\times\A_\omega(\bm k)
  = \frac{c}{\omega}\bm k\times\E_\omega(\bm k).
\end{equation}
Writing
$\E_\omega(\bm k)
=\sum_{\sigma=\pm1}E_{\sigma\bm k}
\hat{\bm e}_\sigma(\hat{\bm k})$
and using
$\hat{\bm k}\times\hat{\bm e}_\sigma
=-\ii\sigma\hat{\bm e}_\sigma$,
we obtain
\begin{equation}
  B_{\sigma\bm k}=-\ii\sigma E_{\sigma\bm k}.
  \label{eq:B-helicity}
\end{equation}
Consequently, the mode amplitudes of the vector potentials
satisfy
\begin{equation}
  a_{\sigma\bm k}
  = -\ii\frac{c}{\omega}E_{\sigma\bm k},
  \qquad
  c_{\sigma\bm k}
  = -\ii\frac{c}{\omega}B_{\sigma\bm k}
  = -\sigma\frac{c}{\omega}E_{\sigma\bm k}
  = -\ii\sigma a_{\sigma\bm k},
\end{equation}
where $c_{\sigma\bm k}$ denotes the circular-basis Fourier
coefficient of $\C_\omega$.

\subsection{Intensity and circular polarization}

To relate the field amplitudes to the optical intensity inside
a material, we consider a homogeneous, isotropic, transparent
medium with real refractive index $n$ and unit relative magnetic
permeability. The amplitudes in this subsection refer to the
fields inside the medium.

For a transverse plane wave propagating along $\zhat$, Maxwell's
equations give
\begin{equation}
    \B_\omega=n\zhat\times\E_\omega \,.
  \label{eq:Bfield}
\end{equation}
The cycle-averaged Poynting vector is therefore
\begin{equation}
  \langle\bm S\rangle_t
  = \frac{c}{8\pi}
    \Reop
    \left(\E_\omega\times\B_\omega^\star\right)
  = \frac{nc}{8\pi}
    \left(|E_R|^2+|E_L|^2\right)\zhat.
\end{equation}
The intensities of the two circular polarization components
are
\begin{equation}
  I_\sigma=\frac{nc}{8\pi}|E_\sigma|^2,
  \qquad I_\sigma\geq0,
  \label{eq:intensity-medium}
\end{equation}
with intensity measured in
${\rm erg\,s^{-1}\,cm^{-2}}$.
For a paraxial beam, these expressions apply locally to
leading order in the paraxial approximation.

The total intensity and circular-polarization intensity
difference are
\begin{equation}
  I=I_R+I_L,
  \qquad
  \DI=I_R-I_L.
\end{equation}
Using the circular-basis identities in Eq.~\eqref{eq:cpb},
we obtain
\begin{equation}
  \zhat\cdot\Imop
  \left(\E_\omega^\star\times\E_\omega\right)
  = |E_R|^2-|E_L|^2.
  \label{eq:circular-identity}
\end{equation}
Consequently,
\begin{equation}
  \DI=\frac{nc}{8\pi}\,
  \zhat\cdot\Imop
  \left(\E_\omega^\star\times\E_\omega\right).
  \label{eq:deltaI-bilinear-sm}
\end{equation}
Thus, the field bilinear entering the longitudinal inverse
Faraday response measures the difference between the two
circular polarization intensities.

In Cartesian components, the same identity reads
\begin{equation}
  \begin{aligned}
    \zhat\cdot\Imop
    \left(\E_\omega^\star\times\E_\omega\right)
    &= \Imop
       \left(E_x^\star E_y-E_y^\star E_x\right)\\
    &= 2\Imop(E_x^\star E_y)\\
    &= -\ii\left(E_x^\star E_y-E_y^\star E_x\right).
  \end{aligned}
  \label{eq:cartesian-identity}
\end{equation}
The last expression is real because
$E_x^\star E_y-E_y^\star E_x$ is purely imaginary.

Finally, the transverse-field relation in Eq.~\eqref{eq:A-E-phasor}
remains valid in the homogeneous medium. It gives
\begin{equation}
  \Imop
  \left(\E_\omega^\star\times\E_\omega\right)
  = \frac{\omega^2}{c^2}
    \Imop
    \left(\A_\omega^\star\times\A_\omega\right).
  \label{eq:vecpot-identity}
\end{equation}
This bilinear is independent of the optical time and describes
the zero-frequency combination of the monochromatic field
amplitudes.

\section{Inverse Faraday effect and optical spin angular momentum}

In the transparent regime, the longitudinal magnetization
induced by the inverse Faraday effect is related to the
circular-polarization intensity difference by \cite{pershan1966theoretical}
\begin{equation}
  M_\parallel^{\rm IFE}
  = \frac{V\lambda_0}{2\pi c}\DI
  = \frac{V}{\omega}\DI,
  \label{eq:pershan-sm}
\end{equation}
where $V$ is the Verdet constant,
$\lambda_0=2\pi c/\omega$ is the vacuum wavelength,
and $\DI=I_R-I_L$ refers to the optical intensities inside
the material.
We consider a homogeneous, isotropic, nonmagnetic medium
and neglect dispersion corrections to the optical spin
density.

The cycle-averaged canonical spin angular momentum density
of the optical field in this medium is
\cite{Bliokh2017}
\begin{equation}
  \svec
  = \frac{1}{16\pi\omega}
    \Imop\left[
      n^2\E_\omega^\star\times\E_\omega
      + \B_\omega^\star\times\B_\omega
    \right].
  \label{eq:spin-dual}
\end{equation}
It is measured in ${\rm erg\,s\,cm^{-3}}$ and reduces to
the vacuum expression for $n=1$.
Like magnetization, spin angular momentum density is an
axial vector that is odd under time reversal and even
under spatial inversion.

For a transverse plane wave propagating along $\zhat$,
using the relation in Eq.~\eqref{eq:Bfield} implies
\begin{equation}
  \Imop
  \left(\B_\omega^\star\times\B_\omega\right)
  = n^2\Imop
  \left(\E_\omega^\star\times\E_\omega\right).
\end{equation}
Consequently,
\begin{equation}
  \svec
  = \frac{n^2}{8\pi\omega}
    \Imop
    \left(\E_\omega^\star\times\E_\omega\right)
  = \frac{n^2}{8\pi\omega}
    \left(|E_R|^2-|E_L|^2\right)\zhat.
  \label{eq:spin-circular}
\end{equation}
These relations also apply locally to leading order
for a paraxial beam.

Defining $s_\parallel=\svec\cdot\zhat$ and using
Eq.~\eqref{eq:intensity-medium}, we obtain
\begin{equation}
  \DI
  = \frac{nc}{8\pi}
    \left(|E_R|^2-|E_L|^2\right)
  = \frac{c\omega}{n}s_\parallel.
  \label{eq:deltaI-spin}
\end{equation}
Substitution into Eq.~\eqref{eq:pershan-sm} gives
\begin{equation}
  M_\parallel^{\rm IFE}
  = \frac{Vc}{n}s_\parallel.
  \label{eq:M-spin}
\end{equation}
The Verdet constant is measured in
${\rm G^{-1}\,cm^{-1}}$, so the resulting magnetization
has units ${\rm erg\,G^{-1}\,cm^{-3}}$.

Equation~\eqref{eq:M-spin} expresses the longitudinal
inverse Faraday response in terms of the canonical optical
spin density under the stated plane wave or paraxial
and nondispersive assumptions.

%###############
\section{The topological inverse Faraday effect}
We provide a detailed derivation of the topological inverse Faraday effect.

%###################
\subsection{Expressing the inverse Faraday effect in terms of optical helicity}

We express the longitudinal inverse Faraday response in terms of
the optical helicity density of a classical electromagnetic field.
As in the preceding section, we consider a homogeneous, isotropic,
transparent medium with real refractive index $n$ and unit relative
magnetic permeability, and neglect dispersion corrections.
All field amplitudes refer to the fields inside the material.

Optical helicity density is a pseudoscalar that is even under
time reversal and odd under spatial inversion. Its cycle-averaged
expression in the nondispersive medium considered here is
\cite{Alpeggiani2018}
\begin{equation}
 h=-\frac{n}{8\pi\omega}
 \Imop(\E_\omega^\star\cdot\B_\omega),
 \qquad
 [h]=\mathrm{erg\,s\,cm^{-3}}.
 \label{eq:helicity-density_supp}
\end{equation}
For $n=1$, this reduces to the vacuum expression
\cite{bliokh2013dual,bliokh2015transverse}.

For a transverse plane wave propagating along $\hat{\mathbf z}$,
Maxwell's equations give Eq.~\eqref{eq:Bfield}.
Using the circular basis introduced above, this becomes
\begin{equation}
 \E_\omega=E_R\hat{\mathbf e}_R+E_L\hat{\mathbf e}_L,
 \qquad
 \B_\omega=-inE_R\hat{\mathbf e}_R
           +inE_L\hat{\mathbf e}_L.
\end{equation}
The orthogonality of the circular basis vectors therefore yields
\begin{equation}
 \Imop(\E_\omega^\star\cdot\B_\omega)
 =-n\left(|E_R|^2-|E_L|^2\right).
\end{equation}
Substitution into Eq.~\eqref{eq:helicity-density_supp} gives
\begin{equation}
 h=\frac{n^2}{8\pi\omega}
   \left(|E_R|^2-|E_L|^2\right)
  =\frac{n^2}{8\pi\omega}\,
   \hat{\mathbf z}\cdot
   \Imop(\E_\omega^\star\times\E_\omega).
 \label{eq:h-circular_supp}
\end{equation}
These relations also hold locally to leading order for a
paraxial beam propagating along $\hat{\mathbf z}$.

Under these assumptions, the helicity density equals the
longitudinal canonical spin angular momentum density,
$h=s_\parallel$.
However, $h$ is a
pseudoscalar, whereas $\mathbf s$ is an axial vector. Hence, the equality with $s_\parallel$ refers specifically to the spin projection along the propagation direction and is not
a general local identity for arbitrary structured fields.

Using the circular-component intensities from
Eq.~\eqref{eq:intensity-medium}, the intensity difference is
\begin{equation}
 \DI=I_R-I_L
 =\frac{nc}{8\pi}\left(|E_R|^2-|E_L|^2\right)
 =\frac{c\omega}{n}\,h.
 \label{eq:deltaI-h}
\end{equation}
Inserting this relation into the inverse Faraday response
in Eq.~\eqref{eq:pershan-sm} gives
\begin{equation}
 M_\parallel^{\rm IFE}
 =\frac{V\lambda_0}{2\pi c}\,\DI
 =\frac{V}{\omega}\,\DI
 =\frac{Vc}{n}\,h,
 \label{eq:M-h_supp}
\end{equation}
where $\lambda_0=2\pi c/\omega$ is the vacuum wavelength.
With $[V]=\mathrm{G^{-1}\,cm^{-1}}$, the resulting
magnetization density has units
$\mathrm{erg\,G^{-1}\,cm^{-3}}$. Equation~\eqref{eq:M-h_supp} expresses the longitudinal
inverse Faraday response in terms of optical helicity density
within the stated plane wave or paraxial and nondispersive
approximations.

%###############
\subsection{Quantum inverse Faraday effect and optical hopfion illumination}
We consider a spatially localized, quasimonochromatic optical
hopfion inside a homogeneous, isotropic, transparent medium.
We retain the assumptions of unit relative magnetic permeability
and negligible dispersion. The field has a narrow bandwidth
around $\omega_0$, and optical-cycle averages are evaluated
at a fixed time of the slowly varying envelope.

The sample dimensions are much larger than the spatial extent
of the optical wave packet in every direction. At the time of
interest, the field is well inside the sample and negligible
at its boundaries. Spatial integrals of the optical response
can therefore be extended to all space. The average
magnetization is nevertheless defined over the finite physical
sample volume $V_{\rm sample}$, including the unilluminated
material. Throughout this section, equalities are understood
within the large-sample, narrowband, forward paraxial, and
nondispersive approximations.

Using the optical helicity density defined in
Eq.~\eqref{eq:helicity-density_supp}, the total electromagnetic
helicity is
\begin{equation}
 \begin{aligned}
 \Hem
 &\equiv\int_{\mathbb R^3}h\,\dd^3r \\
 &=-\frac{n}{8\pi\omega_0}
 \int_{\mathbb R^3}
 \Imop(\E_{\omega_0}^\star\cdot\B_{\omega_0})\,\dd^3r,
 \qquad
 [\Hem]=\mathrm{erg\,s}.
 \end{aligned}
 \label{eq:helicity-volume}
\end{equation}
All field amplitudes refer to the fields inside the medium. For a forward paraxial wave packet propagating along
$\hat{\mathbf z}$, Eq.~\eqref{eq:h-circular_supp} gives
\begin{equation}
 \begin{aligned}
 \Hem
 &=\frac{n^2}{8\pi\omega_0}
 \int_{\mathbb R^3}
 \hat{\mathbf z}\cdot
 \Imop(\E_{\omega_0}^\star\times\E_{\omega_0})\,\dd^3r \\
 &=\frac{n^2}{8\pi\omega_0}
 \int_{\mathbb R^3}
 \left(|E_R|^2-|E_L|^2\right)\,\dd^3r.
 \end{aligned}
 \label{eq:helicity-volume-circular}
\end{equation}

We define the sample-averaged circular-polarization intensity
difference as
\begin{equation}
 \overline{\DI}
 \equiv\frac{1}{V_{\rm sample}}
 \int_{\rm sample}\DI(\mathbf r)\,\dd^3r.
 \label{eq:deltaI-sample-average}
\end{equation}
Using Eq.~\eqref{eq:intensity-medium} and extending the field
integral to all space yields
\begin{equation}
 \begin{aligned}
 \overline{\DI}
 &=\frac{nc}{8\pi V_{\rm sample}}
 \int_{\mathbb R^3}
 \left(|E_R|^2-|E_L|^2\right)\,\dd^3r \\
 &=\frac{c\omega_0}{nV_{\rm sample}}\Hem.
 \end{aligned}
 \label{eq:deltaI-helicity-volume}
\end{equation}

The sample-averaged magnetization follows from the local inverse
Faraday response in Eq.~\eqref{eq:M-h_supp}:
\begin{equation}
 \begin{aligned}
 \overline{M}_\parallel^{\rm IFE}
 &\equiv\frac{1}{V_{\rm sample}}
 \int_{\rm sample}M_\parallel^{\rm IFE}(\mathbf r)\,\dd^3r \\
 &=\frac{V}{\omega_0}\overline{\DI}
 =\frac{Vc}{nV_{\rm sample}}\Hem,
 \qquad
 [\overline{M}_\parallel^{\rm IFE}]
 =\mathrm{erg\,G^{-1}\,cm^{-3}}.
 \end{aligned}
 \label{eq:M-helicity-volume}
\end{equation}
Here $V$ denotes the Verdet constant. The averaging volume is
the physical sample volume and remains finite despite the extension of the field integrals to all space.
To characterize the field topology, we assume that the map
defining the Hopf index approaches a unique,
direction-independent value at spatial infinity.
This permits the compactification
$\mathbb R^3\cup\{\infty\}\simeq S^3$ and the definition of an
integer Hopf index $\QH$.

In Ra\~nada-type electromagnetic field constructions, helicity
integrals over the complete spatial domain can be related to
Hopf indices after specifying the dimensional field
normalization \cite{ranada1997two,arrayas2017knots}.
For the present application, suppose that the chosen field
family satisfies
\begin{equation}
 \Hem=\mathcal H_0\QH,
 \qquad
 \QH\in\mathbb Z,
 \qquad
 [\mathcal H_0]=\mathrm{erg\,s}.
 \label{eq:classical-hopf-normalization}
\end{equation}
The classical normalization scale $\mathcal H_0$ is specified
by the field construction independently of $\QH$ and held
fixed when comparing different topological sectors.
The applicability of
Eq.~\eqref{eq:classical-hopf-normalization} must be established
for the physical electromagnetic helicity in the medium.
A Hopf index of the normalized polarization texture alone
does not establish this relation.

If the chosen field family satisfies this condition within
the approximations used above, the sample-averaged intensity
difference becomes
\begin{equation}
 \overline{\DI}
 =\frac{c\omega_0\mathcal H_0}{nV_{\rm sample}}\QH,
 \label{eq:deltaI-Hopf}
\end{equation}
and the corresponding average magnetization is
\begin{equation}
 \overline{M}_\parallel^{\rm IFE}
 =\frac{Vc\mathcal H_0}{nV_{\rm sample}}\QH.
 \label{eq:M-Hopf-conditional}
\end{equation}
Thus, at fixed field normalization and sample volume, the
average inverse Faraday response is proportional to the Hopf
index within this field family.
The magnitude of the response retains its dependence on the
classical field amplitude. Under a common real rescaling
$\E\rightarrow\alpha\E$ and $\B\rightarrow\alpha\B$, the
topological index is unchanged, whereas
$\Hem\rightarrow\alpha^2\Hem$ and
$\mathcal H_0\rightarrow\alpha^2\mathcal H_0$.
Consequently, the average magnetization scales as $\alpha^2$.
The integer character of $\QH$ therefore constrains the
response only when the classical normalization is held fixed.

\end{document}